# Analytical Design of a Secure Edge–Cloud Watchlist Identification Pipeline for Road Surveillance

Saad Said Alqahtany[1], Toqeer Ali Syed[1], Abdulwahid Al Abdulwahid[2] and Ali Akarma[1,3*]

[1] Faculty of Computer and Information System, Islamic University of Madinah, Madinah, Saudi Arabia
s.alqahtany@iu.edu.sa, toqeer@iu.edu.sa, 443059463@stu.iu.edu.sa
[2] Department of Computer and Information Technology, Jubail Industrial College, Jubail Industrial City, Saudi Arabia
abdulwahida@rcjy.edu.sa
[3] AI V&V Lab, King Fahd University of Petroleum and Minerals, Dhahran, Saudi Arabia
Corresponding author: 443059463@stu.iu.edu.sa

**Abstract.** *Motivation.* Roadside cameras searching for people on a court-authorized watchlist see millions of uninvolved drivers a day, so uplink, cloud load, and wrongful stops must be held down together. *Objective.* We design a fail-closed edge–cloud pipeline for open-set face identification and derive how one edge threshold sets its error, capacity, latency, and alert precision. *Methodology.* An edge IR-18 gate forwards only quality-qualified candidates, each encrypted, signed, and committed to a permissioned ledger, to an IR-50 cloud stage that verifies them before decryption. Chain-rule identities condition cloud rates on edge acceptance, so cascade error is propagated without assuming independent stages. *Findings.* Across 1,000 cameras the edge forwards 1.205% of probes, cutting uplink from 245.76 to 2.96 Mbit/s and cloud inference by 98.80%, for a 2.5-point loss in true-positive identification rate (85.5% versus 88.0%) at an equal false-positive identification rate of $9.6 \times 10^{-6}$. *Impact.* Positive predictive value falls from 89.9% to 8.2% as prevalence drops from $10^{-4}$ to $10^{-6}$, so an alert is a lead for a human analyst, never an enforcement trigger. *Novelty.* One model ties open-set error, capacity, provenance, and base rates to a single threshold. Its recognition rates are specified operating points, and we give the protocol to measure them.

**Keywords:** Open-set face identification, Edge–cloud computing, Road surveillance, Permissioned ledger, Base-rate analysis.

## 1 Introduction

Police and transport agencies mount roadside cameras to find people on court-authorized watchlists, such as wanted suspects or missing persons. Three facts make this hard. Almost every driver a camera sees is not on the list, glare and window tint degrade the face image, and one false match can put an innocent driver through a police stop. Quality-adaptive margins such as AdaFace [1] tolerate degraded images but leave the decision threshold to the operator, and blur and low resolution widen one-to-many error and its demographic gaps [2, 3]. Tracklet templates [4] and stream-adapted models [5] raise accuracy, but a model that keeps adapting cannot reproduce the decision behind an alert months later. FrameHopper [6], OsmoticGate [7], and the edge–cloud detector of Chen *et al.* [8] cut bandwidth by filtering at the edge, but they tune that filter for detection, where a skipped frame is cheap. In watchlist search a probe dropped at the edge is a lost identification. Ledger throughput depends on topology [9], roadside perception under rare optical conditions lacks certifiable evaluation [10], and face templates are invertible [11] and legally sensitive [12]. No existing work states what one edge threshold costs at once in missed targets, uplink, cloud load, ledger demand, latency, and false stops. We close that gap with an analytical design in which the edge forwards only quality-qualified candidates, each committed to a permissioned ledger that the cloud checks before decryption. We handle cascade error in three ways. Cloud rates are conditioned on edge acceptance, so the chain rule is exact without assuming independent stages. Acquisition, edge, and cloud losses are tracked separately, which isolates losses the cloud can never recover. A sensitivity analysis bounds how far correlated backbone errors may raise the cloud false-match rate before the conclusions change. All recognition rates are specified operating points, not measurements.

# 2 Related Work and Research Gap

Table 1 compares the closest systems. ArcFace [13], AdaFace [1], and PETALface [14] improve embeddings, but none fixes the operating threshold that sets false-alarm volume. IJB-S [15] is the closest surveillance benchmark, yet its fixed cameras lack oncoming glare and tint. Load-following policies in cyber-physical infrastructure [16] and edge–cloud analytics [6–8] partition work by compute budget. Digital twins [17] and agentic smart-city frameworks [18, 19] use permissioned ledgers for chain of custody but do not cost them on a real-time alert path. Our contribution is solving Bayes’ rule jointly with the cascade error and capacity models. The last column records the price: we do not measure recognition rates.

**Table 1.** Closest prior systems against the properties a roadside watchlist pipeline needs.

| Work | Open-set threshold | Edge–cloud split | Ledger | Base-rate analysis | Rates measured |
| --- | --- | --- | --- | --- | --- |
| FrameHopper [6] | No | Yes | No | No | Yes |
| OsmoticGate [7] | No | Yes | No | No | Yes |
| Chen *et al.* [8] | No | Yes | No | No | Yes |
| Lopez-Lopez *et al.* [5] | Yes | No | No | No | Yes |
| Honar Pajooh *et al.* [9] | No | No | Yes | No | Yes |
| This work | Yes | Yes | Yes | Yes | No (specified) |

# 3 System and Analytical Method

## 3.1 Architecture and Decision Flow

Fig. 1 follows one probe through four stages, and its badges 01–07 mark the decision flow. A central authority (top band) signs the galleries and both models and issues hardware-backed device keys. On a roadside NVIDIA Jetson Orin NX, the capture gate (01) rejects a probe outside the envelope of Sect. 3.2 and overwrites its crops. The edge search (02) embeds a qualified probe with IR-18 and purges it if it fails Eq. (2), removing 98.8% of non-target probes at the balanced point. The remaining 1.2% are encrypted with AES-256-GCM and signed (03), and a Fabric smart contract [20] commits a manifest binding camera, sequence number, time, versions, and ciphertext digest (04). On an NVIDIA A10 GPU the cloud checks receipt, signature, freshness, sequence, and digest before decryption (05) and quarantines any failure. A valid payload is decrypted and searched with IR-50 (06), and a cloud reject is deleted within 24 h. An authorized analyst reviews each accepted candidate with its provenance record (07), and the pipeline never triggers a stop by itself. Fig. 2 gives the message sequence.

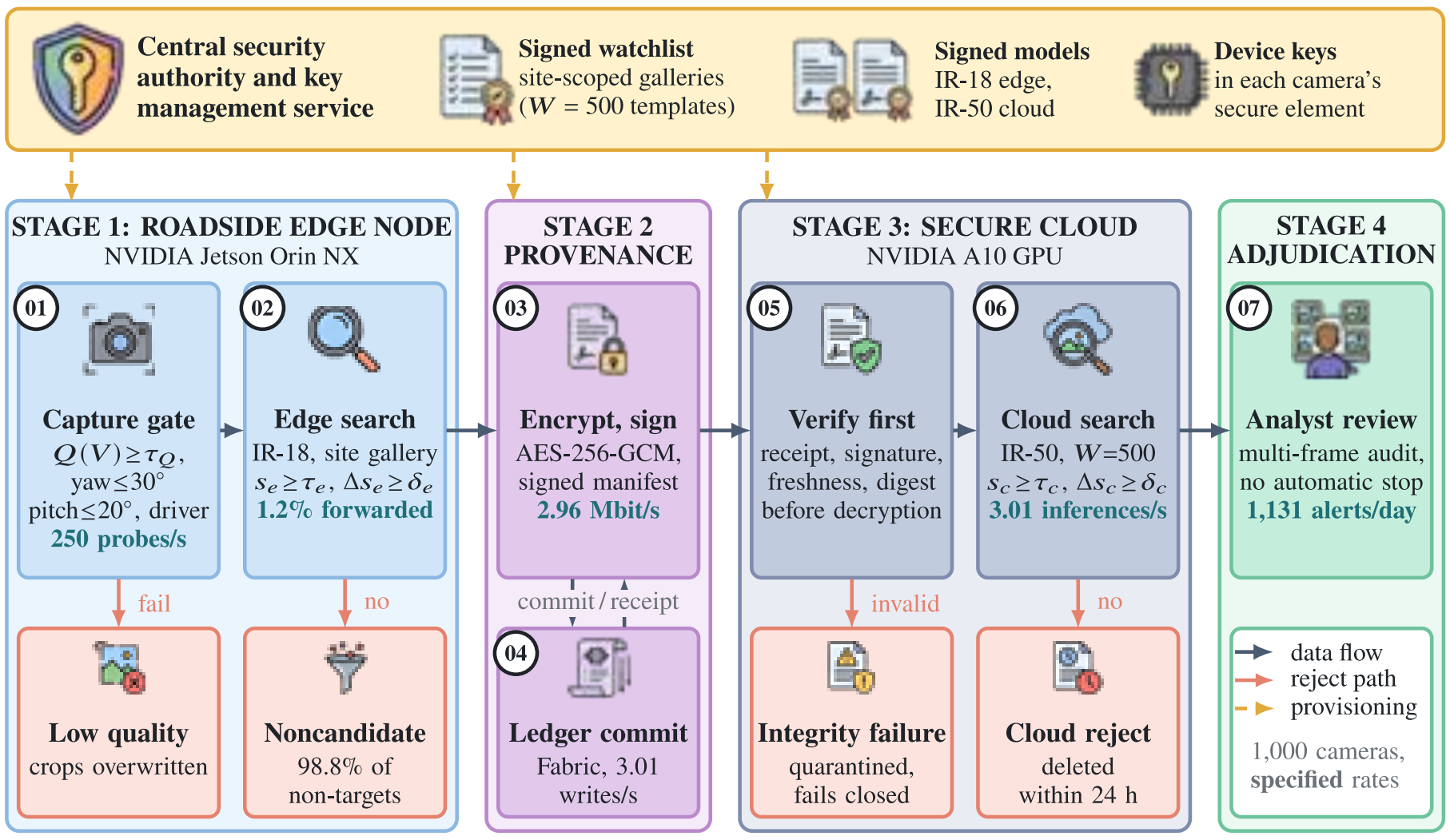

**Fig. 1.** Fail-closed edge–cloud pipeline. Badges 01–07 follow one qualified probe from capture to analyst review, and coral cards are the reject paths. Rates are fleet totals at the balanced operating point and are specified, not measured.

## 3.2 Quality Gate and Open-Set Decision

Each site holds a signed gallery of $W_s$ of the $W$ central templates. For an $L_2$-normalized probe embedding $\mathbf{x}_k$ at stage $k \in \{e, c\}$ (edge or cloud) over gallery $\mathcal{G}_k$, the score is

$$s_k(\boldsymbol{x}_k) = \max_{\boldsymbol{g} \in \mathcal{G}_k} \boldsymbol{x}_k^{\mathrm{T}} \boldsymbol{g} \tag{1}$$

Let $\Delta s_k$ be the gap between $s_k$ and the best score of the next distinct identity. Stage $k$ accepts only if

$$s_k \geq \tau_k \quad \text{and} \quad \Delta s_k \geq \delta_k \tag{2}$$

so the decision space is the enrolled identities plus an explicit reject, which a closed-set softmax cannot express. Probes are compared only inside a capture envelope: at least 40 interocular pixels, yaw within 30°, pitch within 20°, an unoccluded eye region, quality above $\tau_Q$, and a shutter of at most 1/1,000 s, for the driver seat only. Thresholds follow from the specified rates, so the analysis is reproducible without them: on identity-disjoint calibration data, $\tau_e$ and $\delta_e$ sit at the $(1 - q_e)$ quantile of the non-mated top score and gap, and $\tau_c$ and $\delta_c$ at the $(1 - q_c)$ quantile among edge-accepted non-mated probes. Enrollment retrains neither network.

### 3.3 Cascade, Capacity, and Base-Rate Model

FPIR and TPIR follow ISO/IEC 19795-1 [21]. Let $\pi$ be the prevalence of watchlist subjects among qualified probes, $q_e$ and $r_e$ the edge acceptance probabilities for non-target and target probes, and $q_c$ and $r_c$ the cloud acceptance probabilities among edge candidates. Because the cloud rates are conditioned on edge acceptance, the chain rule is exact with no independence assumption:

$$\text{FPIR}_{\text{cas}} = q_{\text{e}} q_{\text{c}}, \quad \text{TPIR}_{\text{cas}} = r_{\text{e}} r_{\text{c}} \tag{3}$$

These probe-level rates condition on a qualified probe. Passage-level rates condition on a target vehicle passage and add the acquisition yield $a$, the probability that a passage yields a qualified probe:

$$\text{TPIR}_{\text{pass}} = a r_{\text{e}} r_{\text{c}}, \quad \text{FNIR}_{\text{pass}} = 1 - a r_{\text{e}} r_{\text{c}} \tag{4}$$

For $N$ cameras, $\lambda$ qualified probes/s per camera, and an $S$-byte payload, the candidate rate $R$, uplink $B$, and cloud inference rate $G$ are

$$R = N\lambda[(1 - \pi)q_{\text{e}} + \pi r_{\text{e}}], \quad B = 8SR, \quad G = R \tag{5}$$

and ledger demand equals $R$. Cloud-only routing gives $G_0 = N\lambda$ and $B_0 = 8SN\lambda$. The share of true alerts is the positive predictive value,

$$\text{PPV} = \frac{\pi \text{TPIR}_{\text{cas}}}{\pi \text{TPIR}_{\text{cas}} + (1 - \pi)\text{FPIR}_{\text{cas}}} \tag{6}$$

which depends on $\pi$ while FPIR does not. Setting PPV = 0.5 gives the largest conditional cloud false-match rate that keeps most alerts true:

$$q_{\text{c}}^{*} = \frac{\pi \text{TPIR}_{\text{cas}}}{(1 - \pi) q_{\text{e}}} = 3.6 \times 10^{-3} \tag{7}$$

### 3.4 Fail-Closed Provenance Protocol and Threat Model

The adversary can intercept, modify, delay, or replay traffic and present revoked credentials. Signing keys never leave each camera’s secure element. Each threat meets a named check (Fig. 2). A replayed payload repeats a sequence number or fails the freshness window, a modified ciphertext fails the committed SHA-256 digest, a forged manifest fails signature verification, a revoked device or stale gallery fails the smart-contract membership and version checks, and an uplink or ledger outage yields no receipt, so the pipeline fails closed. Every rejection happens before decryption. These are design properties under standard cryptographic assumptions, not results of executed attacks, and a compromised sensor below the trust boundary can still sign a false observation.

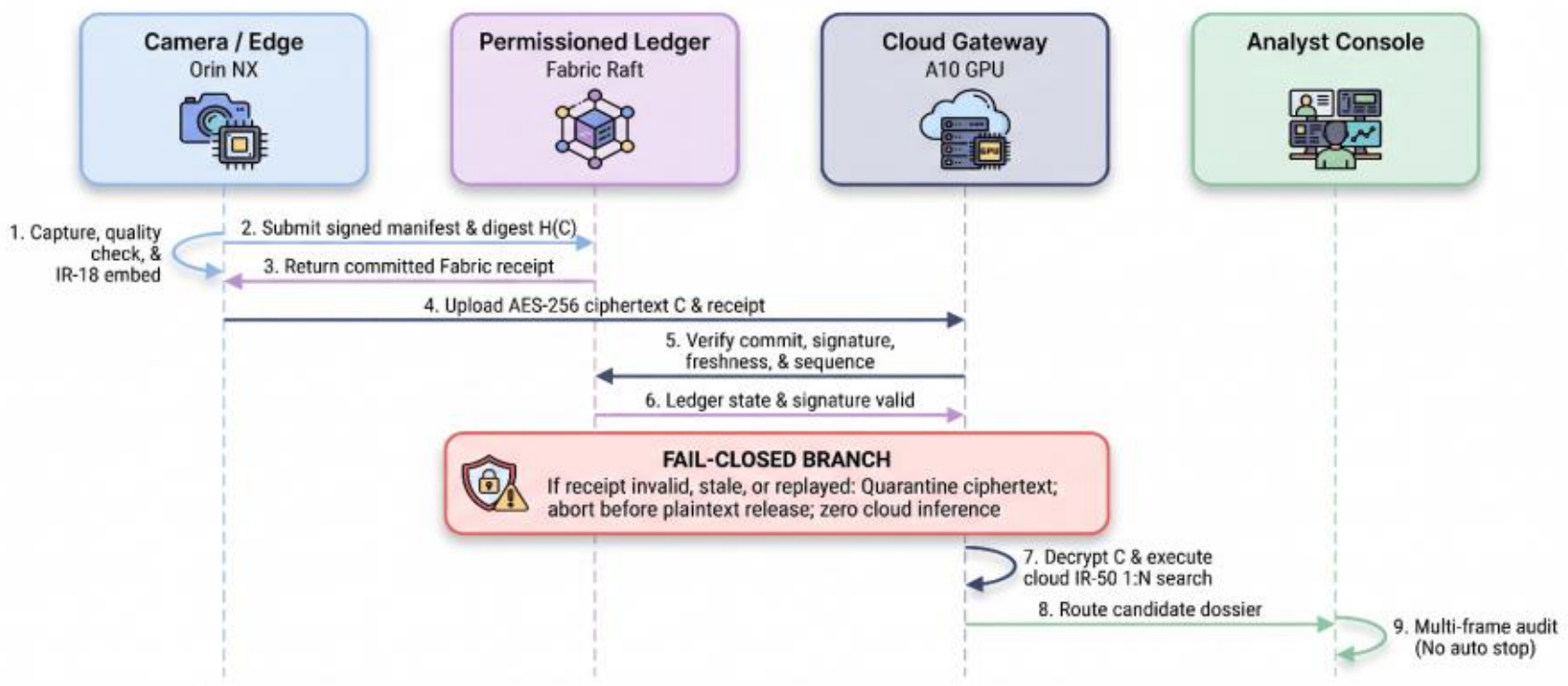

**Fig. 2.** Message sequence of the fail-closed protocol. An invalid, stale, or replayed receipt ends the flow before plaintext release and cloud inference.

## 4 Results and Discussion

### 4.1 Parameters and Status of Each Number

The modeled deployment has $W = W_s = 500$, $d = 512$, $N = 1{,}000$, $\lambda = 0.25\ \mathrm{s}^{-1}$, $S = 120$ KiB, $\pi = 5 \times 10^{-5}$, and $a = 0.85$, or 250 probes/s and $2.16 \times 10^{7}$ probes/day. The stage rates of Table 2 and the 88.0% cloud-only TPIR of Table 3 are specified operating points. Every bandwidth, alert, and PPV figure is computed exactly from them by Eqs. (3)–(7) with a script available from the authors. The stage timings of Table 4 are measured on a Jetson Orin NX 16 GB, an A10, and a four-peer Fabric network with Raft ordering. No recognition rate here is a measurement.

### 4.2 Operating Points and Error Propagation

At the balanced point of Table 2, Eq. (3) gives $0.95 \times 0.90 = 85.5\%$ probe-level TPIR and $0.012 \times 8.0 \times 10^{-4} = 9.6 \times 10^{-6}$ cascade FPIR. Per target passage, acquisition loses 15% and the edge 4.25 more points. This pre-cloud loss of 19.25% is unrecoverable because the cloud never sees those probes. The cloud loses 8.1 points more, leaving a passage-level TPIR of 72.7%. Pre-cloud loss is 2.4 times the cloud loss, so capture quality matters most. Moving from the strict to the high-recall point raises passage-level TPIR from 64.3% to 77.1% but multiplies false alerts 22-fold, from 35 to 778 a day.

**Table 2.** Three specified operating points. Probe-level rates condition on a qualified probe within the site gallery scope. Passage-level TPIR conditions on a target passage and applies $a = 0.85$.

| Quantity | High recall | Balanced | Strict |
| --- | --- | --- | --- |
| Edge non-target acceptance $q_e$ (%) | 3.0 | 1.2 | 0.4 |
| Edge TPIR $r_e$ (%) | 97.5 | 95.0 | 89.0 |
| Cloud conditional FPIR $q_c$ ($\times 10^{-4}$) | 12.0 | 8.0 | 4.0 |
| Cloud conditional TPIR $r_c$ (%) | 93.0 | 90.0 | 85.0 |
| Probe-level TPIR $r_e r_c$ (%) | 90.7 | 85.5 | 75.7 |
| Cascade FPIR $q_e q_c$ ($\times 10^{-6}$) | 36.0 | 9.6 | 1.6 |
| Passage-level TPIR $a\ r_e r_c$ (%) | 77.1 | 72.7 | 64.3 |
| Uplink (Mbit/s) | 7.38 | 2.96 | 0.99 |
| False alerts per day | 778 | 207 | 35 |
| PPV at $\pi = 5 \times 10^{-5}$ (%) | 55.7 | 81.7 | 95.9 |

## 4.3 Capacity and Baseline Comparison

At the balanced point Eq. (5) gives 3.01 candidates/s, 1.205% of the 250 probes/s, so uplink falls from 245.76 to 2.96 Mbit/s and cloud inference from 250 to 3.01 per second, a 98.80% cut in each (Fig. 3(a)). Ledger demand is 3.01 writes/s. In Table 3, edge-only operation sends metadata alone but raises 259,187 false alerts a day, 1,250 times the cascade. Cloud-only operation gains 2.5 points of TPIR at the same FPIR and 207 false alerts a day, at 83 times the load. The cascade suits any deployment where uplink or cloud capacity binds.

**Table 3.** Three configurations at $2.16 \times 10^7$ qualified probes/day and $\pi = 5 \times 10^{-5}$. TPIR and FPIR are probe-level. The cloud-only threshold is specified to match the cascade FPIR.

| Configuration | TPIR (%) | FPIR | False alerts/day | Uplink (Mbit/s) | Cloud inf. ($s^{-1}$) |
| --- | --- | --- | --- | --- | --- |
| Edge only | 95.0 | $1.2 \times 10^{-2}$ | 259,187 | metadata | 0 |
| Cloud only | 88.0 | $9.6 \times 10^{-6}$ | 207 | 245.76 | 250.00 |
| Two-stage cascade | 85.5 | $9.6 \times 10^{-6}$ | 207 | 2.96 | 3.01 |

## 4.4 Alert-Path Latency

The per-stage P95 values of Table 4 sum to 915 ms. That sum equals the end-to-end P95 only when stage delays are comonotone, that is, all stages slow down together [22].

Quantiles do not add in general. The distribution-free union bound only gives $P(T > 915\text{ ms}) \leq 9 \times 0.05 = 0.45$. Fitting a log-normal law to each stage’s median and P95 and sampling stages independently ($2 \times 10^5$ draws) gives an end-to-end P95 of 702 ms, with 0.7% of alerts above 915 ms. We therefore use 915 ms as a conservative planning value, during which a car at 100 km/h covers 25.4 m. Fabric commit is the largest term (46% of the P95 sum), the price of verifying before decryption.

**Table 4.** Measured alert-path stage timings. The sum of P95 values equals the end-to-end P95 only for comonotone stage delays (Sect. 4.4).

| Stage | Med. (ms) | P95 (ms) | Stage | Med. (ms) | P95 (ms) |
| --- | --- | --- | --- | --- | --- |
| Capture and edge embed | 38 | 65 | Receipt and replay check | 12 | 25 |
| Local 1:N search | 8 | 15 | Decryption | 4 | 8 |
| Encrypt, digest, sign | 6 | 12 | Cloud embed and search | 35 | 70 |
| Fabric commit | 180 | 420 | Route to analyst | 70 | 160 |
| Encrypted upload | 55 | 140 | Sum of stages | 408 | 915 |

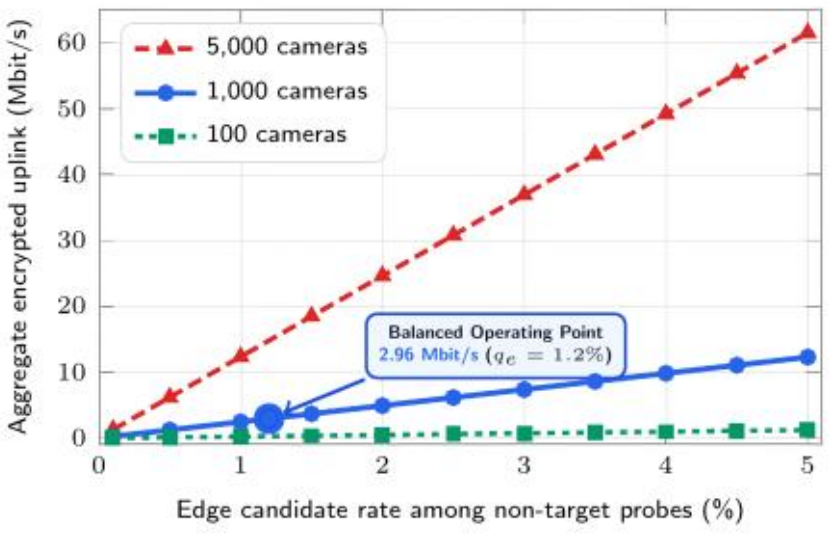

(a)

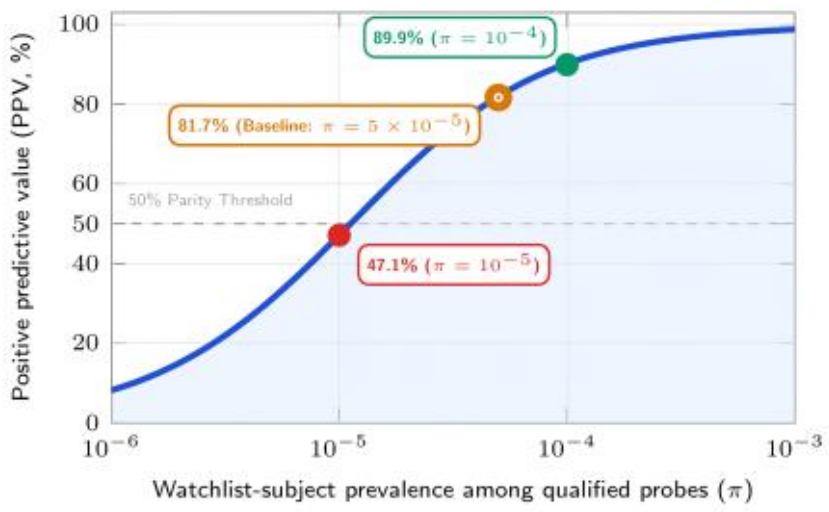

(b)

**Fig. 3.** (a) Aggregate encrypted uplink against the edge candidate rate among non-target probes for 100, 1,000, and 5,000 cameras ($\lambda = 0.25\text{ s}^{-1}$, $S = 120$ KiB). (b) PPV against watchlist prevalence among qualified probes at the balanced point.

### 4.5 Base-Rate Feasibility and Sensitivity

The balanced point raises 207 false alerts a day (0.21 per camera) and 18, 185, 923, and 1,847 a day at $\pi = 10^{-6}$, $10^{-5}$, $5 \times 10^{-5}$, and $10^{-4}$, true alerts, for PPV of 8.2%, 47.1%, 81.7%, and 89.9% (Fig. 3(b)). At $\pi = 10^{-5}$, 53 of every 100 alerts are false, so a low FPIR does not make an alert actionable. Shared backbone initialization can raise $q_c$. By Eq. (7), most alerts at $\pi = 5 \times 10^{-5}$ stay true while $q_c \leq 3.6 \times 10^{-3}$, 4.45 times the specified value, and a tenfold rise gives 2,073 false alerts a day and a PPV of 30.8%. A demographic subgroup with twice the aggregate FPIR sees PPV fall from 81.7% to 69.0%, and a tenfold differential drops it to 30.8%.

### 4.6 Comparison with Prior Work

The cascade wins because it rejects 98.8% of non-targets with a small model where the traffic is and spends IR-50 only on the remaining 1.2%. FrameHopper [6] and OsmoticGate [7] also filter at the edge, but against detection accuracy and compute budget. Our filter is tuned against an identification error rate, so its cost is explicit: 4.25 points of passage-level TPIR. Chen *et al.* [8] show edge–cloud transport for detection, and Eq. (3) shows how identity error survives the split. Ledger demand of 3.01 writes/s is over 30 times below the rate measured on another Fabric deployment [9]. Recognition studies [1, 4, 14] report benchmark accuracy that does not transfer, since the same FPIR yields a PPV from 8.2% to 89.9% depending on prevalence alone.

## 5 Validation Protocol, Ethics, and Limitations

### 5.1 Validation Protocol

The protocol runs the IJB-S surveillance-to-booking and surveillance-to-single tasks [15] and a consented windshield corpus under ethics approval, with identity-disjoint training, calibration, and test sets. It reports all five thresholds, failure to acquire, and FPIR and TPIR with subject-level bootstrap intervals (1,000 resamples). Showing a cascade FPIR of at most $9.6 \times 10^{-6}$ with 95% confidence and zero false matches needs $\ln 20 / 9.6 \times 10^{-6} \approx 312{,}000$ non-mated searches per stratum. Strata cover sex, age band, skin tone, day and night, wet glazing, blur, speed, yaw, and site. Replay, tampering, forged signature, revoked device, stale gallery, and ledger outage each become a conformance test that must end before decryption.

### 5.2 Ethics and Governance

A match is investigative information, never probable cause, and an analyst reviews the evidence before dispatch. Error rates and demographic differentials depend on algorithm, image quality, and operating point [3], so a deployment fails its fairness gate when any declared subgroup’s FPIR or TPIR interval crosses a harm threshold fixed before testing. The EU AI Act restricts real-time remote biometric identification [23] and the Personal Data Protection Law classifies biometrics as sensitive [12], so each deployment needs a legal basis, a proportionality assessment, independent oversight, a complaint channel, and an auditable shutdown [24].

### 5.3 Limitations

The six stage rates and the 88.0% cloud-only TPIR are specified, so derived figures inherit their uncertainty. No threshold, confidence interval, or subgroup rate is reported, the deployment parameters are adopted, inter-stage correlation is not measured, Table 4 gives no run count, and no attack or corridor trial was run.

# 6 Conclusion

The new result is a single model that prices one edge threshold in open-set error, capacity, ledger demand, latency, and base rates, with a fail-closed provenance protocol. At the balanced point the cascade forwards 1.205% of probes, cuts uplink from 245.76 to 2.96 Mbit/s and cloud inference from 250 to 3.01 per second, and gives up 2.5 points of TPIR (85.5% versus 88.0%) at an equal FPIR of $9.6 \times 10^{-6}$, with a 915 ms planning latency. Prior systems report load savings without identification error [6–8] or error without load and prevalence [1, 14]. The firmest finding is the base-rate effect: with FPIR fixed, PPV runs from 89.9% to 8.2% as prevalence falls from $10^{-4}$ to $10^{-6}$, so every alert goes to a human analyst. The conclusions hold while $q_c$ stays below $3.6 \times 10^{-3}$. Recognition rates are specified, not measured. Open gaps are the error correlation between backbones sharing an initialization, real score distributions under glare and tint, and subgroup differentials. Future work will run the protocol of Sect. 5.1.

**Disclosure of Interests.** The authors have no competing interests to declare that are relevant to the content of this article.